\documentclass[11pt]{article}

\usepackage[margin=1in]{geometry}
\usepackage{amsmath,amssymb}
\usepackage{booktabs}
\usepackage{xcolor}
\usepackage{hyperref}
\usepackage{pgfplots}
\pgfplotsset{compat=1.18}
\usepackage{cite}

\hypersetup{colorlinks=true, linkcolor=blue!60!black, citecolor=blue!60!black, urlcolor=blue!60!black}

\newcommand{\nselfcheck}{897{,}864}
\newcommand{\nLQphys}{543k}
\newcommand{\nLGphys}{654k}
\newcommand{\nSQphys}{551k}
\newcommand{\nSGphys}{664k}

\newcommand{\nLuophys}{607k}
\newcommand{\nLuoOneFac}{534k}
\newcommand{\nLuoOneFacDays}{3.5}
\newcommand{\nLQmin}{420k}
\newcommand{\nLGmin}{505k}
\newcommand{\nIQmin}{510k}
\newcommand{\nChphys}{1.05M}
\newcommand{\nChyears}{11}
\newcommand{\nChLrank}{3}
\newcommand{\nChPrank}{13}
\newcommand{\nMagicLo}{0.20}
\newcommand{\nMagicHi}{0.85}
\newcommand{\nRatioLo}{1.3}
\newcommand{\nRatioHi}{2.4}
\newcommand{\nAttAlg}{2.9}
\newcommand{\nAttMagic}{1.21}
\newcommand{\nAttStorage}{2.6}
\newcommand{\nAttQEC}{3.1}
\newcommand{\nAttVol}{4{,}730}
\newcommand{\nInvLo}{12}
\newcommand{\nInvHi}{25}
\newcommand{\nPtQmax}{4}
\newcommand{\nPtSame}{23}
\newcommand{\nPtN}{24}
\newcommand{\nPtLo}{1.45}
\newcommand{\nPtHi}{1.93}
\newcommand{\nKimOutFloorQ}{196.32M}
\newcommand{\nKimOutFloorT}{6}
\newcommand{\nKimInFloorQ}{36.35M}
\newcommand{\nKimInFloorT}{76}
\newcommand{\nKimInY}{4.70M}

\newcommand{\nLQshot}{20.2}

\newcommand{\nLQexp}{39}

\newcommand{\nLQsucc}{0.52}
\newcommand{\nLQfacQ}{125k}
\newcommand{\nRPphys}{4.82M}
\newcommand{\nGidHot}{12.6}
\newcommand{\nGidAll}{17}
\newcommand{\nLGfstar}{4.5}

\newcommand{\nBedgeQ}{0.15}
\newcommand{\nBedgeG}{0.14}
\newcommand{\nSubAq}{497k}
\newcommand{\nSubAsucc}{0.52}
\newcommand{\nSubAexp}{39}
\newcommand{\nSubBq}{459k}
\newcommand{\nSubBsucc}{0.45}
\newcommand{\nSubBexp}{45}
\newcommand{\nIQalg}{16.8}
\newcommand{\nIQexp}{14.5}
\newcommand{\nNVar}{20}
\newcommand{\nNStudy}{11}
\newcommand{\nNSingle}{ten}
\newcommand{\nTthresh}{2\times10^{-10}}
\newcommand{\nGuphys}{479k}
\newcommand{\nGud}{21}
\newcommand{\nGushot}{3.0}
\newcommand{\nGumagic}{0.09}
\newcommand{\nGuexp}{6}
\newcommand{\nGuIQratio}{23}
\newcommand{\nGumin}{364k}
\newcommand{\nGuSucc}{0.89}
\newcommand{\nGuFail}{11}
\newcommand{\nGuClean}{6.49\times10^{-6}}
\newcommand{\nGuBq}{813k}
\newcommand{\nGuBd}{25}
\newcommand{\nGuBexp}{5.2}
\newcommand{\nChFF}{5.7}
\newcommand{\nChMemR}{6}
\newcommand{\nChMem}{6.3}
\newcommand{\nChCCZ}{0.54}
\newcommand{\nChHW}{10}
\newcommand{\nFacSTlo}{13}
\newcommand{\nFacSThi}{56}
\newcommand{\nFacQhi}{23}

\newcommand{\nFacNw}{eight}
\newcommand{\nTstLo}{99}
\newcommand{\nTstHi}{425}
\newcommand{\nInQ}{529k}
\newcommand{\nInD}{21}
\newcommand{\nInExp}{9.4}
\newcommand{\nInGQ}{766k}
\newcommand{\nInMin}{484k}
\newcommand{\nSenLQdense}{478k}
\newcommand{\nSenGUsparse}{566k}
\newcommand{\nSenLQd}{21}
\newcommand{\nSenLQhalf}{459k}
\newcommand{\nSenINhalf}{529k}
\newcommand{\nSenLQdouble}{543k}
\newcommand{\nSenINdouble}{627k}
\newcommand{\nSenINdd}{23}
\newcommand{\nLQmemTwentyOne}{0.145}
\newcommand{\nGidDlo}{27}
\newcommand{\nGidDmid}{25}

\newcommand{\nInBQ}{769k}
\newcommand{\nFacCut}{1.25\times10^{8}}
\newcommand{\nGidBhi}{0.69}
\newcommand{\nLuoBeatN}{six}
\newcommand{\nLuoBeatLo}{1{,}191}
\newcommand{\nLuoBeatHi}{1{,}457}
\newcommand{\nInExpLo}{8.2}
\newcommand{\nInAlgLo}{1.26}
\newcommand{\nInAlgHi}{1.34}
\newcommand{\nKhQ}{558k}
\newcommand{\nKhD}{21}
\newcommand{\nKhPost}{21}
\newcommand{\nKhPrime}{6.3}
\newcommand{\nKhSucc}{0.77}
\newcommand{\nKhMagic}{0.20}
\newcommand{\nKhFleetA}{7.3}
\newcommand{\nKhFleetB}{20.7}
\newcommand{\nKhAllA}{0.04}
\newcommand{\nKhAllB}{7.68\times10^{-5}}
\newcommand{\nKhFacQ}{661k}
\newcommand{\nKhFacSucc}{0.95}
\newcommand{\nKhFacFleetA}{8.6}
\newcommand{\nKhFacFleetB}{24.5}
\newcommand{\nKhFacAllA}{0.49}
\newcommand{\nKhFacAllB}{0.13}
\newcommand{\nKhHoldHd}{23}
\newcommand{\nKhHoldHq}{662k}
\newcommand{\nKhHoldDd}{27}
\newcommand{\nKhHoldDq}{896k}
\newcommand{\nPCt}{1.87}
\newcommand{\nPCst}{1.55}
\newcommand{\nHotFive}{60}
\newcommand{\nGidHotN}{185}
\newcommand{\nNScen}{12}
\newcommand{\nNSens}{12}

\newcommand{\nLQPphys}{1.67M}

\title{\textbf{Quantum Attacks on P-256 and secp256k1:\\ An Apples-to-Apples Fault-Tolerant\\ Cost Audit Through 2026}}
\author{Konstantinos Karagiannis\thanks{Senior Director, Quantum Computing Services, Protiviti. Email: \href{mailto:konstantinos.karagiannis@protiviti.com}{konstantinos.karagiannis@protiviti.com}}}
\date{December 28, 2026}

\begin{document}
\maketitle

\begin{abstract}
Estimates of the quantum resources needed to break 256-bit elliptic curves fell sharply in 2026, but the headline figures mix logical and physical qubits, \texttt{secp256k1} and NIST P-256, single-shot and expected runtimes, and different error-correction stacks. We re-cost \nNVar\ circuit variants from \nNStudy\ studies (2017--2026) under one fault-tolerant model with three surface-code stacks, the most aggressive calibrated to Gidney's 2025 RSA-2048 layout. (1)~Google's figure of fewer than 500{,}000 physical qubits at $p=10^{-3}$ is consistent with our model only with a leaner layout, looser fault budget or denser cold storage than our default (lowest in our grid: \nLQmin\ for its low-qubit circuit, \nLGmin\ for its low-gate circuit). Splitting the attack into 102 short runs (Guang et al.) reaches \nGuphys\ at default settings if runs corrupted by hardware faults can be detected and discarded; if the 102 runs must instead share a single fault budget, it needs \nGuBq. (2)~If cultivated T states have the error reported at $p=10^{-3}$, the \nNSingle\ single-run 2026 circuits that use them directly have expected runtimes \nRatioLo--\nRatioHi$\times$ their single-shot times, mostly from magic-state faults. (3)~Fewer logical qubits do not mean fewer physical qubits: Chevignard et al.'s 1{,}193-qubit P-256 circuit ranks \nChLrank rd in logical and \nChPrank th in physical qubits, and needs about \nChMemR--\nChyears\ years over its 22 runs even if faulty runs can be discarded. (4)~Across two matched circuit pairs and twelve scenarios, P-256 needs the same physical qubits as \texttt{secp256k1} to within \nPtQmax\% and \nPtLo--\nPtHi$\times$ the expected runtime. (5)~Khattar et al.'s 21-second primed attack needs about \nKhFleetA M physical qubits across 13 machines, and if every machine must run fault-free it succeeds with probability \nKhAllA\ per attempt. We also correct accounting errors in the literature, including the attribution of Chevignard et al.'s P-224 figures to 256-bit curves. Code and data are provided as ancillary files.
\end{abstract}

\section{Introduction}
\label{sec:intro}

Shor's algorithm~\cite{Shor1994,ProosZalka2003} solves the elliptic-curve discrete logarithm problem (ECDLP) in polynomial time, threatening web PKI built on NIST P-256 and cryptocurrencies built on \texttt{secp256k1}. Concrete logical estimates fell from 2{,}330 logical qubits and $1.26\times10^{11}$ Toffoli gates (Roetteler et al.~\cite{Roetteler2017}) through windowed arithmetic (H\"aner et al., 2020~\cite{Haner2020}) and amortized multi-key attacks (Litinski~\cite{Litinski2023}). In 2026 a wave of preprints pushed different corners of the space--time trade-off: depth-optimized circuits for P-256 (Kim et al.~\cite{Kim2026}); a residue-number-system circuit with $3.12n+o(n)$ qubits asymptotically (Chevignard, Fouque and Schrottenloher~\cite{Chevignard2026}); undisclosed, zero-knowledge-certified \texttt{secp256k1} circuits with $\le 1{,}200$ logical qubits and $\le 90$M Toffolis, projected to need fewer than 500{,}000 physical qubits (Babbush et al.~\cite{Babbush2026}); open circuits that match them and cover generic primes (Schrottenloher~\cite{Schrottenloher2026}) and that IonQ then reduced to $\approx 39$M Toffolis (H\"aner et al., IonQ~\cite{HanerIonQ2026}); an extended-Euclidean inversion with 835 core qubits (Luo et al.~\cite{Luo2026}); a single-run frontier from Initio Intelligence down to 24.9M Toffolis~\cite{Initio2026}; and attacks split into many short runs (Guang et al.~\cite{Guang2026}) or spread across a fleet of primed machines (Khattar et al.~\cite{Khattar2026}).

Read side by side, these headlines look contradictory, because they measure different things. Some report logical qubits and others physical qubits; some target \texttt{secp256k1} and others P-256; some quote single-shot, ``primed'' or amortized runtimes; and each physical estimate assumes its own error-correction stack. Planners need to know which differences are real.

\paragraph{Contributions.} (i)~An accounting audit of \nNVar\ circuit variants that normalizes register conventions, repetitions and curves, and corrects several figures that are misquoted downstream (Section~\ref{sec:accounting}). (ii)~A single, transparent cost model with three surface-code stacks that share one error model, failure budget and execution schedule, calibrated to Gidney's 2025 layout~\cite{GidneyRSA2025} (Section~\ref{sec:model}). (iii)~The conditions under which the sub-500k headline is consistent with a shared model, an explicit magic-state fault budget, the resulting rank inversions, a decomposition of progress since 2017, a P-256 versus \texttt{secp256k1} comparison, and a physical costing of primed multi-machine attacks (Section~\ref{sec:results}). We make no timeline forecast; every physical figure is conditional on the stated hardware parameters.

\paragraph{Related work.} Ha, Lee and Heo~\cite{Ha2024} costed the 2017--2020 circuits on surface codes and observed that more logical qubits need not mean more physical qubits; we quantify that effect for the 2026 circuits. Gu et al.~\cite{Gu2025} analyze Shor's ECDLP algorithm on a two-dimensional lattice with an improved adder; for P-256 they give about 4{,}300 logical qubits but no Toffoli or T count, so their design is not in Table~\ref{tab:inventory}. Pappalardo et al.~\cite{Pappalardo2026} compile Shor's algorithm on cat qubits and tabulate whole-algorithm, per-run ECDLP costs that distinguish P-256 from \texttt{secp256k1} and report Chevignard et al.'s P-256 figures correctly; for \texttt{secp256k1} they estimate 29{,}588 cat qubits and about an hour. Dallaire-Demers et al.~\cite{DallaireDemers2025} map a compiled ECDLP circuit onto surface, cat and LDPC-cat codes. Other estimates use non-surface-code architectures: neutral atoms with high-rate qLDPC codes for P-256 (Cain et al.~\cite{Cain2026}), a trapped-ion qLDPC design for \texttt{secp256k1} (19{,}397 physical qubits, $\approx$26 days~\cite{HanerIonQ2026}), and cat qubits~\cite{Gouzien2023,Pappalardo2026}. We do not re-cost those architectures; where such a study introduces a new logical circuit (IonQ's), that circuit appears in Table~\ref{tab:inventory}. A recent systematic review~\cite{Baradziej2026} tabulates published ECDLP estimates without re-costing them under shared assumptions. Two further 2026 lines of work have no full-algorithm cost at 256 bits. The open ECDSA.Fail effort optimizes \texttt{secp256k1} point-addition circuits, scored per addition under its own accounting, and reports a low-width circuit with 813 qubits~\cite{ECDSAFail2026}. Jo and Lee give an algorithm with $\frac{5}{2}n+o(n)$ logical qubits and $\widetilde{O}(n^2)$ Toffolis but leave concrete estimates open~\cite{JoLee2026}. Table~\ref{tab:inventory} includes every circuit we found, in work posted through December 26, 2026, that reports logical qubits and Toffoli (or T) counts for a complete 256-bit attack. Guang et al.~\cite{Guang2026} split \texttt{secp256k1} key recovery into 102 short runs of 1{,}246 logical qubits and $\approx$11.9M Toffolis each, using a point-addition core from the ECDSA.Fail leaderboard; they give no physical estimates, and we cost their design alongside the others. Initio Intelligence's technical report gives a frontier of three single-run designs with 1{,}380--2{,}022 logical qubits and 24.9--28.2M Toffolis~\cite{Initio2026}; it is not peer reviewed and releases no code, but it meets our rule, so its three points are in Table~\ref{tab:inventory}. Khattar et al.~\cite{Khattar2026} split Shor's algorithm into a pre-key phase that primes each machine and a one-addition post-key phase, and spread key recovery across 13 quantumly or 37 classically networked machines to reach about 21~s after the key appears; they build on IonQ's circuit and give no physical estimates, which we supply in Section~\ref{sec:fleet}. What we add is the re-costing of the circuits in Table~\ref{tab:inventory} on shared surface-code stacks, the sensitivity of the sub-500k result to layout and budget, and paired P-256/\texttt{secp256k1} comparisons.

\section{Accounting audit}
\label{sec:accounting}

Table~\ref{tab:inventory} lists the logical inputs. All qubit counts include the 16-qubit window register wherever the circuit uses $w=16$ windowed additions; T-counts are converted at 4~T per Toffoli~\cite{Jones2013,Gidney2018}. Seven corrections or clarifications matter before any error correction is applied.

\begin{enumerate}
  \item \textbf{Chevignard et al.\ is 1{,}193 qubits and 22 runs for P-256.} Their Table~8 gives 1{,}098 qubits and $2^{38.10}$ Toffolis for \emph{P-224}, and 1{,}193 qubits, $2^{38.98}$ Toffolis per run and 22 runs on average for P-256 ($2^{43.44}$ Toffolis in total)~\cite{Chevignard2026}. The P-224 figure has propagated into 256-bit comparisons: Luo et al.\ quote 1{,}098 qubits for a 256-bit curve~\cite[Table~2]{Luo2026}, and Babbush et al.\ quote about 1{,}100 for $n=256$~\cite[arXiv version, p.~7]{Babbush2026}; others report the P-256 figures correctly~\cite{DallaireDemers2025,Pappalardo2026}.
  \item \textbf{Litinski's 50M Toffolis are amortized.} The per-key cost is $(44+65/k)\times10^6$ Toffolis over $k$ parallel instances. His single-instance 2D-local baseline uses 6{,}000 logical qubits and 109M Toffolis per key (with state reuse), which he costs at distance 28 and 9.4M physical qubits~\cite[Sec.~2.1]{Litinski2023}.
  \item \textbf{Window registers.} Babbush et al.\ certify 1{,}175 and 1{,}425 qubits for the point-addition core~\cite[App.~A]{Babbush2026}; Schrottenloher reports 1{,}192 and 1{,}446 plus 16 window qubits~\cite{Schrottenloher2026}; IonQ reports 1{,}457, within Schrottenloher's 1{,}462 including the window, which bounds its width~\cite{HanerIonQ2026}. Luo et al.'s 835 is compared in their own table against the \emph{core} counts and uses the same $w=16$ windows~\cite[Sec.~6.4]{Luo2026}, so the like-for-like figure is 851. The Toffoli totals for Babbush et al.'s, Schrottenloher's, IonQ's and Luo et al.'s circuits count 28 windowed point additions plus their table lookups, the count Schrottenloher takes from Babbush et al.~\cite[Eq.~(1)]{Schrottenloher2026}.
  \item \textbf{Single-shot, primed and expected runtimes.} Babbush et al.'s 18 and 23~minutes are single-shot times at 15~$\mu$s per Toffoli for their 70M and 90M Toffoli bounds (Tables~\ref{tab:inventory} and~\ref{tab:main} use the certified counts of 64.4M and 81.0M); the widely quoted 9~minutes is the ``primed'' time, available whenever the generator-dependent half of phase estimation can be run before the target key is known~\cite[p.~8]{Babbush2026}. We report single-shot times and \emph{expected} times that include failed shots, and do not use primed times. Khattar et al.\ extend priming to fleets of machines; their 21-second figure is a post-key latency, and Section~\ref{sec:fleet} costs the machines that produce it.
  \item \textbf{Depth-optimized headlines.} Kim et al.'s physical estimates for P-256 (11.7M qubits and 23.9~min in-place; 132.3M and 1.7~min out-of-place, at a 1~$\mu$s cycle) set the surface-code distance from the Clifford-gate count rather than from the memory spacetime volume, and are paced by distillation throughput rather than reaction time~\cite[Sec.~6.2, Table~6]{Kim2026}.
  \item \textbf{secp256k1 is cheaper than P-256.} Schrottenloher's \texttt{secp256k1} savings come from its pseudo-Mersenne prime $2^{256}-f$ with small $f\approx2^{32}$~\cite{Schrottenloher2026}; IonQ's further reductions rely on the same structure~\cite{HanerIonQ2026}. P-256's offset is $\approx 2^{224}$, so, absent a P-256-specific circuit, we cost P-256 with Schrottenloher's generic-prime circuits ($+46\%$ Toffolis). P-256's prime has a sparse Solinas form, so a circuit built for it could narrow that gap; none is published, and our P-256 figures are in that sense conservative.
  \item \textbf{Verifiability.} Babbush et al.'s circuits are undisclosed and certified by a Groth16 proof; Initio Intelligence describes its constructions and gate-count formulas but releases no code; all other inputs in Table~\ref{tab:inventory} are open circuits or explicit derivations.
\end{enumerate}

\begin{table}[t]
\centering
\caption{Logical inputs (\nNVar\ variants, \nNStudy\ studies). $Q_L$ includes window registers; ``runs'' is the number of independent executions per key (expected for Chevignard et al., fixed for Guang et al.). Roetteler et al.\ report Toffoli depth rather than T-depth. Evidence (Ev.): Pub, reported by the original authors; Der, derived by a documented conversion (window register, 4~T per Toffoli, or the 28-addition total); Und, derived from certified bounds on an undisclosed circuit. Modeling assumptions are listed in Section~\ref{sec:model}. $^\dagger$Generic-prime circuit, used for P-256.}
\label{tab:inventory}
\small
\begin{tabular}{@{}llrrrrl@{}}
\toprule
Circuit & Curve & $Q_L$ & Toffolis & T-depth & Runs & Ev. \\
\midrule
Roetteler '17 & P-256 & 2{,}330 & $1.26\times10^{11}$ & $1.16\times10^{11}$ & 1 & Pub \\
H\"aner '20 Low-W & P-256 & 2{,}124 & $1.85\times10^{9}$ & $2.13\times10^{9}$ & 1 & Der \\
H\"aner '20 Low-T & P-256 & 2{,}619 & $5.80\times10^{8}$ & $7.73\times10^{8}$ & 1 & Der \\
H\"aner '20 Low-D & P-256 & 2{,}871 & $1.44\times10^{9}$ & $1.88\times10^{7}$ & 1 & Der \\
Litinski '23 k=1 & generic & 6{,}000 & $1.09\times10^{8}$ & --- & 1 & Pub \\
Kim '26 In-Place & P-256 & 7{,}454 & $1.39\times10^{9}$ & $7.21\times10^{6}$ & 1 & Pub \\
Kim '26 Out-of-Place & P-256 & 129{,}050 & $4.91\times10^{8}$ & $5.77\times10^{5}$ & 1 & Pub \\
Chevignard '26 RNS & P-256 & 1{,}193 & $5.42\times10^{11}$ & --- & 22 & Pub \\
Babbush '26 Low-Q & k1 & 1{,}191 & $8.10\times10^{7}$ & --- & 1 & Und \\
Babbush '26 Low-G & k1 & 1{,}441 & $6.44\times10^{7}$ & --- & 1 & Und \\
Schrottenloher '26 Low-Q (k1) & k1 & 1{,}208 & $7.25\times10^{7}$ & --- & 1 & Der \\
Schrottenloher '26 Low-G (k1) & k1 & 1{,}462 & $5.76\times10^{7}$ & --- & 1 & Der \\
Schrottenloher '26 Low-Q (P-256) & P-256$^\dagger$ & 1{,}208 & $1.06\times10^{8}$ & --- & 1 & Der \\
Schrottenloher '26 Low-G (P-256) & P-256$^\dagger$ & 1{,}462 & $8.45\times10^{7}$ & --- & 1 & Der \\
H\"aner (IonQ) '26 & k1 & 1{,}457 & $3.90\times10^{7}$ & --- & 1 & Pub \\
Luo '26 EEA & generic & 851 & $1.98\times10^{9}$ & --- & 1 & Der \\
Guang '26 split & k1 & 1{,}246 & $1.19\times10^{7}$ & --- & 102 & Pub \\
Initio '26 Low-Q & k1 & 1{,}380 & $2.82\times10^{7}$ & --- & 1 & Pub \\
Initio '26 Low-G & k1 & 2{,}014 & $2.49\times10^{7}$ & --- & 1 & Pub \\
Initio '26 Best-cost & k1 & 2{,}022 & $2.53\times10^{7}$ & --- & 1 & Pub \\
\bottomrule

\end{tabular}
\end{table}

\section{Cost model}
\label{sec:model}

\paragraph{Error model and calibration.} A distance-$d$ patch fails with probability
\begin{equation}
  \varepsilon(d,p)=A\,(p/p_{\text{th}})^{(d+1)/2}
\end{equation}
per round, with $p_{\text{th}}=10^{-2}$ and $A=0.01$, so that $d=25$ reaches $10^{-15}$ at $p=10^{-3}$, as stated by Gidney~\cite{GidneyRSA2025}. A hot (ordinary) patch occupies $2(d+1)^2$ physical qubits. Cold storage uses yoked surface codes with 2D parity checks~\cite{GidneyYoked2023} at Gidney's density of 430 qubits per logical qubit at the $10^{-15}$ target, i.e.\ $1352/430\approx3.1$ times denser than hot patches; we hold this ratio fixed across $d$. Applied to Gidney's RSA-2048 layout (1{,}280 cold and 257 hot patches, 12.07-hour shots), the model returns $d=25$ and \nselfcheck\ physical qubits, exactly his published total. For this check we count memory faults on a 1{,}600-qubit register with a fault budget of 0.07; the distance stays at \nGidDmid\ for any budget from 0.07 to \nGidBhi, and a budget of 0.05 would need $d=\nGidDlo$. Because Gidney's own component counts and densities fix both constants, this agreement shows that our accounting conventions match his; it does not independently validate their extension to elliptic-curve circuits.

\paragraph{Schedule and failure budget.} Every circuit runs serially and reaction-limited at $1.5\,t_{\text{react}}$ per Toffoli ($t_{\text{react}}=10\,\mu$s, $t_{\text{cycle}}=1\,\mu$s), the assumption Babbush et al.\ use~\cite[p.~8]{Babbush2026}. This pace assumes that lattice surgery is pipelined behind the reaction time. On the slow-clock hardware of Table~\ref{tab:hw}, where $t_{\text{react}}=t_{\text{cycle}}$, that pipelining would need workspace we do not price, so there each Toffoli takes $d$ code cycles instead. We choose the smallest odd $d$ for which the expected number of memory faults per shot, $Q_L\,R\,\varepsilon(d,p)$ over $R$ rounds, is at most the \emph{memory-fault budget} $b$ (default $0.1$). Memory faults alone then make a shot fail with probability at most $1-e^{-b}$; magic-state faults come on top. Shot success is $e^{-(\text{memory faults}+\text{magic faults})}$, and the expected runtime is (runs $\times$ shot time)/success. We call this the expected (hardware-adjusted) runtime. It is not the expected time to key recovery: it counts retries caused by modeled hardware faults only, assumes a faulty shot can be recognized and discarded, and omits algorithmic success probabilities below one (Section~\ref{sec:discussion}).

\paragraph{Three stacks.} All three share the error model, budget and schedule above, so the differences between them isolate storage and magic-state technology.
\begin{itemize}
  \item \textbf{P (planar + distillation):} every logical qubit in a hot patch; CCZ states from two-level Gidney--Fowler factories~\cite{GidneyFowler2019} sized so that Toffoli errors use at most $b/2$, with as many factories as needed to keep pace.
  \item \textbf{C (planar + cultivation):} as P, with magic states from cultivation.
  \item \textbf{Y (yoked + cultivation):} a fraction $f_{\text{hot}}$ of patches is hot (active registers and lattice-surgery workspace) and the rest is in cold storage; $f_{\text{hot}}=10\%$ by default. This is the layout Babbush et al.\ say they assume~\cite[p.~8]{Babbush2026}. In Gidney's RSA layout, \nGidHotN\ of the 1{,}465 non-factory patches (\nGidHot\%) are hot storage and workspace; counting its six factories, \nGidAll\% of all patches are hot. Stack Y charges magic-state production separately, so \nGidHot\% is the comparable figure.
\end{itemize}
Cultivation costs 50{,}000 qubit-rounds per T state, the figure Babbush et al.\ give for a T state of ``sufficiently low error''~\cite[p.~9]{Babbush2026}. They do not state that error, so we assume the rates reported for cultivation itself: $2\times10^{-9}$ at $p=10^{-3}$ and $4\times10^{-11}$ at $p\le5\times10^{-4}$~\cite{GidneyCultivation2024}. This pairing of cost and fidelity is a modeling assumption; Section~\ref{sec:magic} gives the error rate at which it stops mattering. If cultivated T states alone would cause more than one expected fault per shot, the stack instead uses Gidney's 8T-to-CCZ factories fed by cultivation ($24(d+1)^2$ qubits, 150 rounds per CCZ, CCZ error $10^{-12}$~\cite{GidneyRSA2025}). We hold that error fixed at every distance and error rate, and do not extrapolate the cultivation figures below $p=5\times10^{-4}$; both choices are conservative at low $p$, and Section~\ref{sec:rank} shows where the first one matters. Stacks P and C charge one hot patch per logical qubit and nothing for routing, which planar layouts typically need, so their totals are lower bounds.

\section{Results}
\label{sec:results}

\begin{figure}[t]
\centering
\begin{tikzpicture}
\begin{loglogaxis}[
  width=0.95\textwidth, height=7.5cm,
  xlabel={Expected runtime}, ylabel={Physical qubits},
  xmin=300, xmax=1e9, ymin=3e5, ymax=5e8,
  xtick={600, 3600, 86400, 2592000, 31536000, 315360000},
  xticklabels={10\,min, 1\,h, 1\,d, 30\,d, 1\,yr, 10\,yr},
  ytick={5e5, 1e6, 1e7, 1e8},
  yticklabels={500k, 1M, 10M, 100M},
  grid=major, grid style={dashed, gray!30},
  legend style={at={(0.98,0.98)}, anchor=north east, font=\scriptsize},
  tick label style={font=\scriptsize}, label style={font=\small}]
\addplot[red!75!black, dashed, thick, domain=300:1e9] {5e5};
\addlegendentry{500k}
\input{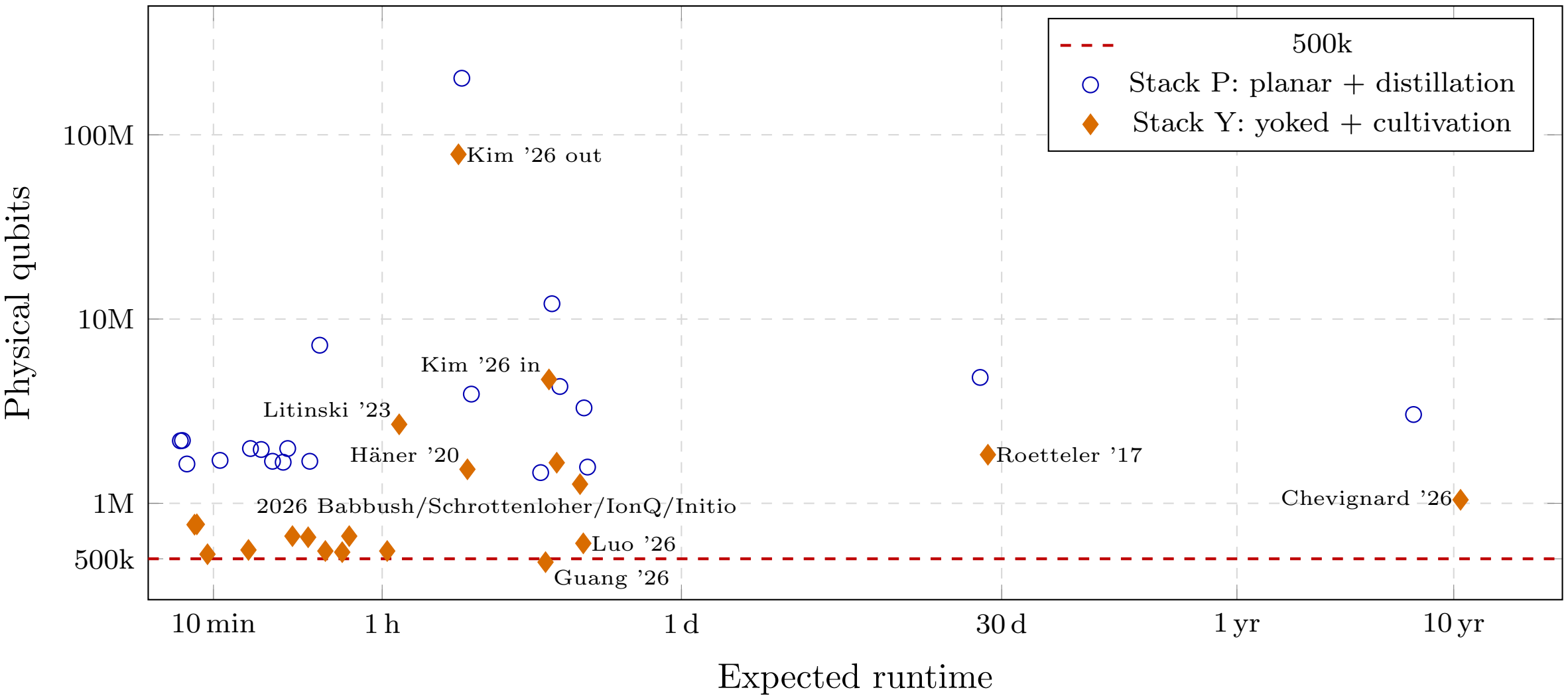}
\end{loglogaxis}
\end{tikzpicture}
\caption{Physical qubits against expected runtime at $p=10^{-3}$ for Stack P (circles) and Stack Y (diamonds); labels mark Stack Y points.}
\label{fig:pareto}
\end{figure}

Table~\ref{tab:main} gives every variant under all three stacks at $p=10^{-3}$, and Figure~\ref{fig:pareto} plots qubits against expected runtime.

\begin{table}[t]
\centering
\caption{Physical cost at $p=10^{-3}$, $t_{\text{cycle}}=1\,\mu$s, $t_{\text{react}}=10\,\mu$s, $b=0.1$. Stacks P and C: total physical qubits. Stack Y ($f_{\text{hot}}=10\%$): code distance, physical qubits, single-shot time, shot success probability and expected time over all runs. Expected time counts hardware faults only; including IonQ's algorithmic success of 0.861 would raise its \nIQexp~min to \nIQalg~min, and Initio's certified 0.744--0.792 would raise its times by \nInAlgLo--\nInAlgHi$\times$. $^\dagger$Generic-prime circuit, used for P-256.}
\label{tab:main}
\footnotesize
\begin{tabular}{@{}llrrrrrrr@{}}
\toprule
& & \textbf{P} & \textbf{C} & \multicolumn{5}{c}{\textbf{Y: yoked + cultivation}} \\
\cmidrule(lr){3-3} \cmidrule(lr){4-4} \cmidrule(l){5-9}
Circuit & Curve & $Q_{\text{phys}}$ & $Q_{\text{phys}}$ & $d$ & $Q_{\text{phys}}$ & Shot & Success & Expected \\
\midrule
Roetteler '17 & P-256 & 4.82M & 4.41M & 29 & 1.84M & 22\,d & 0.84 & 26\,d \\
H\"aner '20 Low-W & P-256 & 3.29M & 3.03M & 25 & 1.27M & 7.7\,h & 0.94 & 8.2\,h \\
H\"aner '20 Low-T & P-256 & 3.92M & 3.70M & 25 & 1.53M & 2.4\,h & 0.98 & 2.5\,h \\
H\"aner '20 Low-D & P-256 & 4.30M & 4.04M & 25 & 1.66M & 6.0\,h & 0.94 & 6.4\,h \\
Litinski '23 k=1 & generic & 7.21M & 6.93M & 23 & 2.68M & 27.3\,min & 0.38 & 1.2\,h \\
Kim '26 In-Place & P-256 & 12.11M & 11.88M & 27 & 4.70M & 5.8\,h & 0.98 & 5.9\,h \\
Kim '26 Out-of-Place & P-256 & 202.72M & 202.54M & 27 & 78.34M & 2.0\,h & 0.91 & 2.2\,h \\
Chevignard '26 RNS & P-256 & 3.03M & 2.36M & 29 & 1.05M & 94\,d & 0.53 & 10.8\,yr \\
Babbush '26 Low-Q & k1 & 1.67M & 1.39M & 23 & 543k & 20.2\,min & 0.52 & 39.2\,min \\
Babbush '26 Low-G & k1 & 1.96M & 1.67M & 23 & 654k & 16.1\,min & 0.59 & 27.3\,min \\
Schrottenloher '26 Low-Q (k1) & k1 & 1.69M & 1.40M & 23 & 551k & 18.1\,min & 0.55 & 32.8\,min \\
Schrottenloher '26 Low-G (k1) & k1 & 1.98M & 1.70M & 23 & 664k & 14.4\,min & 0.62 & 23.1\,min \\
Schrottenloher '26 Low-Q (P-256) & P-256$^\dagger$ & 1.69M & 1.40M & 23 & 551k & 26.6\,min & 0.42 & 1.1\,h \\
Schrottenloher '26 Low-G (P-256) & P-256$^\dagger$ & 1.98M & 1.70M & 23 & 664k & 21.1\,min & 0.50 & 42.3\,min \\
H\"aner (IonQ) '26 & k1 & 1.71M & 1.42M & 21 & 558k & 9.8\,min & 0.67 & 14.5\,min \\
Luo '26 EEA & generic & 1.57M & 1.31M & 25 & 607k & 8.2\,h & 0.97 & 8.5\,h \\
Guang '26 split & k1 & 1.47M & 1.22M & 21 & 479k & 3.0\,min & 0.89 & 5.7\,h \\
Initio '26 Low-Q & k1 & 1.63M & 1.35M & 21 & 529k & 7.1\,min & 0.75 & 9.4\,min \\
Initio '26 Low-G & k1 & 2.18M & 1.96M & 21 & 766k & 6.2\,min & 0.76 & 8.2\,min \\
Initio '26 Best-cost & k1 & 2.19M & 1.97M & 21 & 769k & 6.3\,min & 0.76 & 8.4\,min \\
\bottomrule

\end{tabular}
\end{table}

\subsection{When is the sub-500k headline consistent?}
\begin{figure}[t]
\centering
\begin{tikzpicture}
\begin{semilogxaxis}[
  width=0.9\textwidth, height=6.5cm,
  xlabel={Memory-fault budget $b$ (expected memory faults per shot)},
  ylabel={Hot fraction $f_{\text{hot}}$ (\%)},
  xmin=0.02, xmax=1, ymin=0, ymax=22,
  xtick={0.02,0.05,0.1,0.2,0.5,1}, xticklabels={0.02,0.05,0.1,0.2,0.5,1},
  legend style={at={(0.02,0.55)}, anchor=west, font=\scriptsize},
  tick label style={font=\scriptsize}, label style={font=\small}]
\input{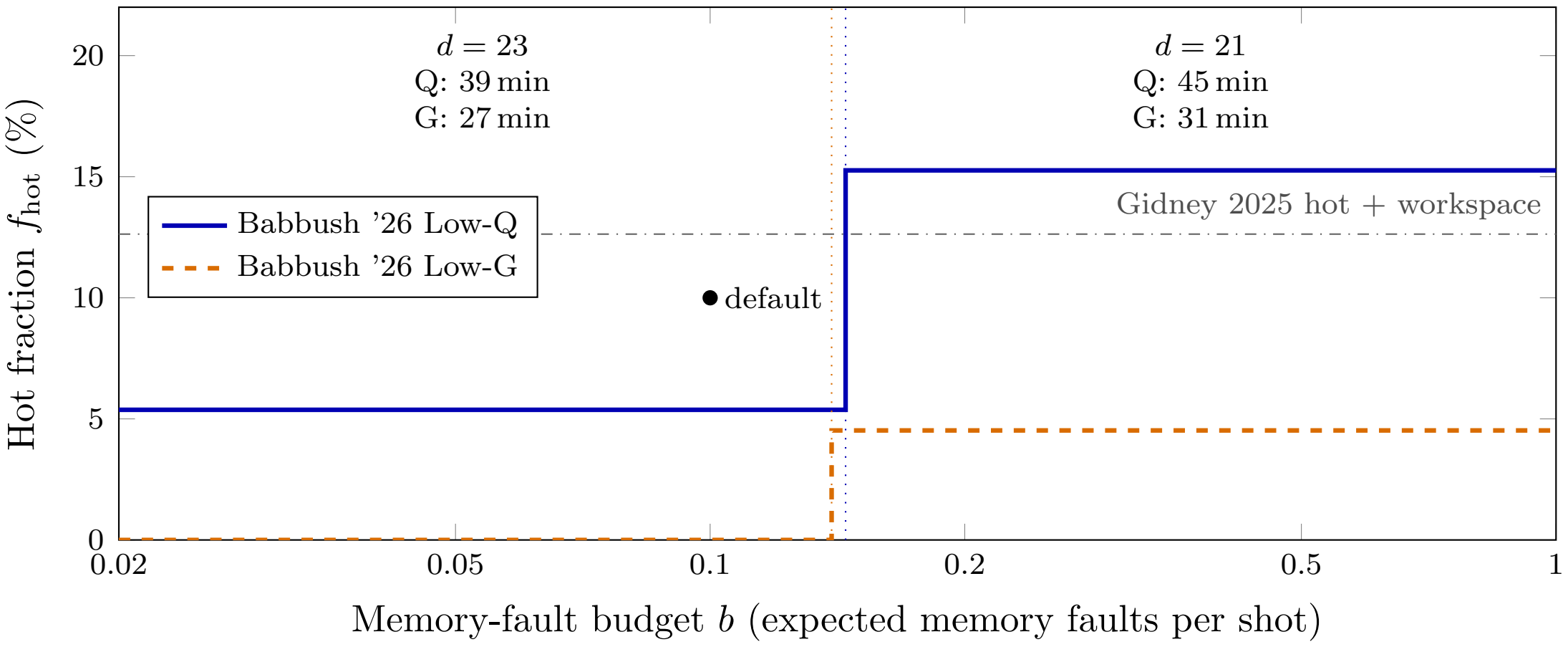}
\end{semilogxaxis}
\end{tikzpicture}
\caption{Hot fraction below which each Babbush et al.\ circuit needs fewer than 500{,}000 physical qubits (Stack Y, $p=10^{-3}$), against the memory-fault budget $b$. Below a line is sub-500k; for $b$ below about \nBedgeG\ the low-gate line lies on the axis, because no hot fraction suffices. Dotted lines mark code-distance changes; labels give the distance and the expected runtime of each circuit in that band (Q: low-qubit, G: low-gate). The dot marks our default; the dash-dotted line marks the hot fraction of Gidney's RSA layout excluding factories.}
\label{fig:threshold}
\end{figure}

Under Stack Y with default settings, Babbush et al.'s low-qubit and low-gate circuits need \nLQphys\ and \nLGphys\ physical qubits. Babbush et al.\ do not publish their layout, hot-region size or budget, so Table~\ref{tab:500k} sweeps the last two and Figure~\ref{fig:threshold} maps the 500k boundary. The sweep identifies conditions under which their figure is consistent with our model; it cannot establish a unique reconstruction of their layout. The low-qubit circuit drops below 500k with $f_{\text{hot}}=5\%$ (\nSubAq; shot success \nSubAsucc, expected \nSubAexp~min), or once $b\ge\nBedgeQ$ lets the distance fall from 23 to 21 (\nSubBq\ at $f_{\text{hot}}=10\%$; success \nSubBsucc, expected \nSubBexp~min). The lower distance is paid for in shot success. The lowest point in our grid for the low-gate circuit is \nLGmin, and for IonQ's 39M-Toffoli circuit \nIQmin; Figure~\ref{fig:threshold} shows the low-gate circuit crossing 500k only below $f_{\text{hot}}=\nLGfstar\%$ with $b\ge\nBedgeG$, a layout leaner than any we tabulate. Since routing and hot--cold interference are not priced, the low-gate result is too close to 500k to call either way; the low-qubit result needs a layout leaner than Gidney's RSA layout (\nGidHot\%). At $f_{\text{hot}}=5\%$ the low-qubit circuit has about \nHotFive\ hot patches for its active registers and all lattice-surgery workspace, against \nGidHotN\ in Gidney's layout. At $p=5\times10^{-4}$ every circuit in Table~\ref{tab:500k} falls below 500k in every layout tested. At $p=10^{-3}$, only Guang et al.'s split design is below 500k with default settings (\nGuphys, $d=\nGud$, lowest in our grid \nGumin): each run lasts \nGushot~min, so it needs the same distance as IonQ's circuit, $d=21$, with 211 fewer logical qubits. Babbush et al.'s and Schrottenloher's circuits need $d=23$. At our default constants, Initio Intelligence's lowest-qubit design is next (\nInQ, $d=\nInD$, lowest in our grid \nInMin). That ordering is narrow: Babbush et al.'s low-qubit circuit misses $d=21$ with \nLQmemTwentyOne\ expected memory faults against a budget of 0.10, and with the error prefactor $A$ halved both circuits need $d=\nSenLQd$ (\nSenLQhalf\ against \nSenINhalf), while with $A$ doubled Initio's needs $d=\nSenINdd$ (\nSenINdouble\ against \nSenLQdouble). Initio's three designs are, however, the fastest single-run circuits in Table~\ref{tab:main} (\nInExpLo--\nInExp~min expected); its two wider designs need \nInGQ\ and \nInBQ. Guang et al.'s design is then the physically smallest circuit in Table~\ref{tab:main}, but its 102 runs take about \nGuexp~h in expectation, \nGuIQratio$\times$ IonQ's expected time. Like Chevignard et al.'s figure (Section~\ref{sec:rank}), this assumes that a run spoiled by a hardware fault can be recognized and discarded. Each run succeeds with probability \nGuSucc, so about \nGuFail\ of the 102 fail, and all 102 are clean with probability only $\nGuClean$. Guang et al.'s decoder discards runs that its own checks flag, but we know of no evidence that hardware-corrupted runs are reliably flagged. If the 102 runs must instead share a single fault budget, for both memory and magic-state faults, the design needs $d=\nGuBd$ and factories, \nGuBq\ in total (\nGuBexp~h expected), above every single-run 2026 circuit except Kim et al.'s depth-optimized designs. All of these 500k comparisons lie within one code distance of the line, and Table~\ref{tab:500k} does not sweep the density of yoked cold storage, which we take from Gidney. With cold storage 20\% denser, Babbush et al.'s low-qubit circuit needs \nSenLQdense\ at default settings; with it 20\% less dense, Guang et al.'s split design needs \nSenGUsparse. The 500k comparisons are therefore conditional on that density as well as on layout and budget.

\begin{table}[t]
\centering
\caption{Stack Y physical qubits across hot fraction $f_{\text{hot}}$ and memory-fault budget $b$ (expected memory faults per shot). Bold: below 500{,}000.}
\label{tab:500k}
\footnotesize
\begin{tabular}{@{}lrrrrrr|rrr@{}}
\toprule
& \multicolumn{6}{c|}{$p=10^{-3}$} & \multicolumn{3}{c}{$p=5\times10^{-4}$, $b=0.10$} \\
& \multicolumn{2}{c}{$f_{\text{hot}}=5\%$} & \multicolumn{2}{c}{$10\%$} & \multicolumn{2}{c|}{$17\%$} & $5\%$ & $10\%$ & $17\%$ \\
Circuit & $b{=}0.10$ & $0.25$ & $0.10$ & $0.25$ & $0.10$ & $0.25$ & & & \\
\midrule
Babbush '26 Low-Q & \textbf{497k} & \textbf{420k} & 543k & \textbf{459k} & 608k & 513k & \textbf{285k} & \textbf{311k} & \textbf{348k} \\
Babbush '26 Low-G & 598k & 505k & 654k & 552k & 734k & 619k & \textbf{342k} & \textbf{374k} & \textbf{419k} \\
Schrottenloher '26 Low-Q (P-256) & 503k & \textbf{425k} & 551k & \textbf{465k} & 617k & 521k & \textbf{289k} & \textbf{316k} & \textbf{353k} \\
Schrottenloher '26 Low-G (P-256) & 606k & 512k & 664k & 560k & 745k & 628k & \textbf{347k} & \textbf{379k} & \textbf{425k} \\
H\"aner (IonQ) '26 & 510k & 510k & 558k & 558k & 626k & 626k & \textbf{346k} & \textbf{378k} & \textbf{423k} \\
Initio '26 Low-Q & \textbf{484k} & \textbf{484k} & 529k & 529k & 593k & 593k & \textbf{328k} & \textbf{359k} & \textbf{402k} \\
Guang '26 split & \textbf{438k} & \textbf{364k} & \textbf{479k} & \textbf{399k} & 537k & \textbf{446k} & \textbf{238k} & \textbf{260k} & \textbf{290k} \\
Luo '26 EEA & 568k & 568k & 607k & 607k & 662k & 662k & \textbf{253k} & \textbf{276k} & \textbf{309k} \\
\bottomrule

\end{tabular}
\end{table}

\subsection{Magic-state faults}
\label{sec:magic}
Babbush et al.\ size cultivation at 50{,}000 qubit-rounds per T state without stating the resulting error. If it reaches the $2\times10^{-9}$ reported for cultivation at $p=10^{-3}$~\cite{GidneyCultivation2024}, the \nNSingle\ single-run 2026 variants that use cultivated T states directly consume about \nTstLo--\nTstHi\ million T states, so each shot incurs \nMagicLo--\nMagicHi\ expected magic-state faults. For Babbush et al.'s low-qubit circuit, shot success falls to \nLQsucc\ and the expected runtime is \nLQexp~min against a single-shot time of \nLQshot~min. Replacing cultivation with 8T-to-CCZ factories restores near-certain success but adds a net \nLQfacQ\ qubits. The effect vanishes at $p\le5\times10^{-4}$, where cultivated T states are about 50 times better. More generally, magic-state faults stay below 0.1 per shot for all \nNSingle\ circuits only if each T state has error below about $\nTthresh$; a cultivation operating point that reaches this at 50{,}000 qubit-rounds would remove the effect. Guang et al.'s shorter runs incur \nGumagic\ expected magic-state faults each. Our rule switches to factories only above one expected fault per shot, which minimizes qubits rather than total cost: for the \nFacNw\ cultivated circuits with at least 0.25 expected magic-state faults per shot (seven 2026 variants and Litinski's), factories would cut spacetime volume (qubits $\times$ expected time) by \nFacSTlo--\nFacSThi\% for at most \nFacQhi\% more qubits. Above $\nFacCut$ Toffolis, cultivated T states alone would bring more than one expected fault per shot at $p=10^{-3}$, so the circuits above that count (Luo et al., H\"aner et al.\ (2020), Kim et al., Chevignard et al., Roetteler et al.) use factories in Stack Y.

\subsection{Logical rank is not physical rank}
\label{sec:rank}
Across all \nNScen\ hardware--stack combinations (four hardware settings, three stacks), \nInvLo--\nInvHi\ pairs of circuits invert: the one with fewer logical qubits needs more physical qubits. Chevignard et al.'s P-256 circuit ranks \nChLrank rd in logical qubits and \nChPrank th or worse in physical qubits everywhere, because $2^{38.98}$ Toffolis per run push it to $d=29$ at $p=10^{-3}$ (\nChphys), and its 22 runs take about \nChMemR--\nChyears\ years in expectation. That range is our modeling result, an expected hardware-adjusted execution time rather than an expected time to key recovery: it treats the runs as independent and assumes a run spoiled by a hardware fault can be discarded; if faulty runs cannot be identified, the classical post-processing may need more runs. About 40\% of the upper figure comes from factory faults: we hold the CCZ error at $10^{-12}$, giving \nChCCZ\ expected faults per run, although factories built at $d=29$ would likely do better. Without factory faults the runs take \nChMem\ years (\nChFF\ fault-free), and the same fixed error keeps the figure near \nChHW\ years at $p=10^{-4}$ (Table~\ref{tab:hw}). In Stack Y at $p=10^{-3}$, Luo et al.'s 851-qubit circuit needs factories (\nLuophys), which costs it first place to \nLuoBeatN\ 2026 circuits with \nLuoBeatLo--\nLuoBeatHi\ logical qubits; pacing it with a single factory recovers \nLuoOneFac\ at \nLuoOneFacDays~days. It is the physically smallest circuit at $p=10^{-4}$ on either clock, while Guang et al.'s split design is smallest at $p=10^{-3}$ and $5\times10^{-4}$ (Table~\ref{tab:hw}). Depth-optimized circuits buy time with qubits: at their T-depth floor in Stack Y (one 10~$\mu$s reaction per T layer, with $f_{\text{hot}}=10\%$ held fixed; factories dominate either way), Kim et al.'s out-of-place circuit finishes in about \nKimOutFloorT~s but needs \nKimOutFloorQ\ physical qubits, and the in-place circuit \nKimInFloorQ\ in \nKimInFloorT~s; run serially, the in-place circuit needs \nKimInY.

\subsection{What changed since 2017}
With the stack fixed (P), moving from Roetteler et al.\ to Babbush et al.'s low-qubit circuit cuts physical qubits by \nAttAlg$\times$ (\nRPphys\ to \nLQPphys) and spacetime volume by about \nAttVol$\times$. With the circuit fixed, cultivation cuts qubits by a further \nAttMagic$\times$ and yoked storage by \nAttStorage$\times$, \nAttQEC$\times$ in total. Algorithms and error-correction architecture contribute about equally to the physical-qubit reduction. Because all stacks share one schedule, runtime differences here come only from the circuits (and from shot success). Cultivation's qubit saving has a runtime cost at $p=10^{-3}$: for Babbush et al.'s low-qubit circuit, Stack C needs \nAttMagic$\times$ fewer qubits than Stack P but runs \nPCt$\times$ longer, for \nPCst$\times$ the spacetime volume.

\subsection{P-256 versus secp256k1}
Costing P-256 with Schrottenloher's generic-prime circuits adds 46\% Toffolis, too few to raise the code distance in any of our twelve scenarios. In \nPtSame\ of \nPtN\ pairwise comparisons (two circuit pairs, twelve scenarios) P-256 needs exactly the same physical qubits as \texttt{secp256k1} (\nSQphys\ and \nSGphys\ at $p=10^{-3}$ in Stack Y); in the remaining one (Stack P, $p=5\times10^{-4}$), larger distillation factories add \nPtQmax\%. Expected runtime is \nPtLo--\nPtHi$\times$ longer. These \nPtN\ comparisons are not independent confirmations: they apply one model to two matched circuit pairs. The upper end occurs at $p=10^{-3}$, where the extra T states also lower shot success. Against IonQ's \texttt{secp256k1} circuit, P-256 is further behind on runtime, but that circuit's savings also rely on the pseudo-Mersenne prime.

\begin{table}[t]
\centering
\caption{Stack Y across hardware for \nNSens\ of the \nNVar\ variants (all are in \texttt{results.json}): physical qubits (code distance) and expected runtime. Slow clock: $t_{\text{cycle}}=t_{\text{react}}=1$\,ms, as for trapped-ion or neutral-atom platforms, still with surface codes; each Toffoli takes $d$ code cycles.}
\label{tab:hw}
\footnotesize
\begin{tabular}{@{}lrrrrrr@{}}
\toprule
& \multicolumn{2}{c}{$p=5\times10^{-4}$} & \multicolumn{2}{c}{$p=10^{-4}$} & \multicolumn{2}{c}{slow clock, $p=10^{-4}$} \\
\cmidrule(lr){2-3} \cmidrule(lr){4-5} \cmidrule(l){6-7}
Circuit & $Q_{\text{phys}}$ ($d$) & Expected & $Q_{\text{phys}}$ ($d$) & Expected & $Q_{\text{phys}}$ ($d$) & Expected \\
\midrule
Roetteler '17 & 1.17M (23) & 25\,d & 522k (15) & 25\,d & 522k (15) & 68.3\,yr \\
Litinski '23 k=1 & 1.87M (19) & 28.0\,min & 681k (11) & 30.6\,min & 686k (11) & 15\,d \\
Kim '26 Out-of-Place & 48.26M (21) & 2.3\,h & 19.55M (13) & 2.4\,h & 19.55M (13) & 87\,d \\
Chevignard '26 RNS & 669k (23) & 10.0\,yr & 297k (15) & 9.9\,yr & 297k (15) & 9{,}852\,yr \\
Babbush '26 Low-Q & 311k (17) & 21.1\,min & 146k (11) & 20.8\,min & 151k (11) & 11\,d \\
Babbush '26 Low-G & 374k (17) & 16.7\,min & 174k (11) & 16.5\,min & 178k (11) & 8\,d \\
Schrottenloher '26 Low-Q (P-256) & 316k (17) & 28.0\,min & 148k (11) & 27.5\,min & 153k (11) & 14\,d \\
Schrottenloher '26 Low-G (P-256) & 379k (17) & 22.2\,min & 176k (11) & 21.8\,min & 181k (11) & 11\,d \\
H\"aner (IonQ) '26 & 378k (17) & 10.0\,min & 175k (11) & 9.9\,min & 180k (11) & 5\,d \\
Initio '26 Low-Q & 359k (17) & 7.2\,min & 167k (11) & 7.1\,min & 172k (11) & 4\,d \\
Guang '26 split & 260k (15) & 5.5\,h & 152k (11) & 5.1\,h & 157k (11) & 155\,d \\
Luo '26 EEA & 276k (19) & 11.6\,h & 142k (13) & 11.3\,h & 144k (13) & 409\,d \\
\bottomrule

\end{tabular}
\end{table}

\subsection{Primed fleets}
\label{sec:fleet}
Khattar et al.\ give no physical estimates for their fleets, so we cost each machine as IonQ's 1{,}457-qubit circuit running 17 pre-key windowed point additions and one post-key addition of $3\cdot2^{16}+1.20\times10^6$ Toffolis. Our schedule reproduces their post-key latency of \nKhPost~s. In Stack Y at $p=10^{-3}$ each machine needs \nKhQ\ ($d=\nKhD$; \nKhPrime~min including priming), so the 13- and 37-machine fleets need about \nKhFleetA M and \nKhFleetB M physical qubits. Two costs fall outside their latency figure. First, each machine's run incurs \nKhMagic\ expected magic-state faults and succeeds with probability \nKhSucc; if every machine's run must be free of hardware faults, a 13-machine fleet succeeds with probability \nKhAllA\ per attempt and a 37-machine fleet with $\nKhAllB$. With 8T-to-CCZ factories each machine needs \nKhFacQ\ and succeeds with probability \nKhFacSucc, so the fleets need \nKhFacFleetA M and \nKhFacFleetB M and succeed with probability \nKhFacAllA\ and \nKhFacAllB. For the 37 classically networked machines, whose runs are combined classically, whether a faulty machine can be detected and its contribution discarded is the same open question as for Guang et al.'s runs. The 13 quantumly networked machines share one entangled computation, so a fault in any of them can corrupt the joint state, and the interconnect's own errors and overhead, which we do not model, come on top. Second, a primed machine must hold its state until the target key appears. Holding it for an hour raises the distance to \nKhHoldHd\ and each machine to \nKhHoldHq; holding it for a day raises them to \nKhHoldDd\ and \nKhHoldDq.

\section{Implications and limitations}
\label{sec:discussion}

For migration planning, two conclusions hold across every scenario we test. First, for the matched implementations we compare, the modeled hardware footprints for P-256 and \texttt{secp256k1} differ by at most \nPtQmax\%, while expected runtime differs by \nPtLo--\nPtHi$\times$. Second, logical-qubit records are not hardware thresholds: physical cost depends jointly on logical width, Toffoli count, error rate, storage density and magic-state fidelity, and the sub-500k regime at $p=10^{-3}$ depends on layout choices that are not yet public.

\paragraph{What these results do not establish.} They give no calendar date for a cryptographically relevant quantum computer. They set no universal physical-qubit threshold: every figure depends on the error rate, layout, magic-state source and failure budget. Equal footprints for P-256 and \texttt{secp256k1} do not imply equal security lifetimes, which also depend on key exposure and usage. Nor do they establish that any manufacturer can build the layouts we cost.

\paragraph{Limitations.} The model is analytic, not a compiled layout: routing congestion, the interference between cold storage and hot work that Gidney budgets 100k qubits for~\cite{GidneyRSA2025}, and decoder latency are not modeled, and workspace is folded into $f_{\text{hot}}$. We assume error suppression by a factor $p_{\text{th}}/p$ per two units of distance ($10\times$ at $p=10^{-3}$) and a fixed hot-to-cold density ratio away from Gidney's anchor. Expected runtimes count hardware faults only: algorithmic success probabilities below one (for example IonQ's estimate of about 0.86~\cite{HanerIonQ2026}) are not applied, apart from the run counts themselves (22 expected runs for Chevignard et al., 102 fixed runs for Guang et al.). Gidney rounds his 897{,}864 qubits up to a million for slack; our figures carry no such margin. Neutral-atom, trapped-ion qLDPC and cat-qubit architectures~\cite{Cain2026,HanerIonQ2026,Gouzien2023,Pappalardo2026,DallaireDemers2025} are outside the model.

\paragraph{Reproducibility.} \texttt{papers.json} records every input with its source table or page; \texttt{ftqc\_model.py} implements the model; and \texttt{audit.py} regenerates every table, both figures and every number in the text, and writes every scenario for all \nNVar\ variants, with SHA-256 digests of its inputs, to \texttt{results.json}. The code uses only the Python standard library and is provided as ancillary files.

\section*{Use of AI tools}
The author designed the study, extracted the data, and wrote the first draft and code. Claude (Anthropic) was used to review the draft, suggest corrections, and rewrite parts of the text and code under the author's direction. The author checked all content and takes full responsibility for it.

\bibliographystyle{plain}
\bibliography{references}

\end{document}